\documentclass[aps,prx,reprint,superscriptaddress,amsmath,amssymb,nofootinbib]{revtex4-2}

\usepackage{graphicx}
\usepackage{dsfont}
\usepackage{xcolor}
\usepackage[colorlinks=true, allcolors=blue!60!black]{hyperref}
\usepackage{tikz}
\usetikzlibrary{positioning, arrows.meta, fit, calc}

\newcommand{\bth}{\theta}
\newcommand{\tth}{\tilde{\theta}}
\newcommand{\Jn}{I_{\mathrm{n}}}
\newcommand{\E}{\mathbb{E}}
\newcommand{\hMpc}{h\,\mathrm{Mpc}^{-1}}

\begin{document}

\title{Field-Level Fisher Information: Where Cosmic Structure Remembers Its Initial Conditions}
\author{Ce Sui}
\email{csui1@jh.edu}
\affiliation{Department of Physics and Astronomy,
Johns Hopkins University, Baltimore, MD 21218, USA}

\author{Benjamin D. Wandelt}
\affiliation{Department of Physics and Astronomy,
Johns Hopkins University, Baltimore, MD 21218, USA}
\affiliation{Department of Applied Mathematics and Statistics,
Johns Hopkins University, Baltimore, MD 21218, USA}

\date{\today}

\begin{abstract}
Gravitational evolution erases information about the initial conditions of the Universe. How much survives depends on where, on what scale, and on the local initial tidal tensor. We develop a method to map this information by learning the Fisher matrix of the initial field from forward simulations, without evaluating a likelihood. Building on Fisher score matching, a learned likelihood score trains a model of the Fisher matrix as a function of the field itself, represented by structured operators that avoid forming the dense matrix, which has $7\times10^{10}$ entries for the $64^{3}$ field studied here. Applied to particle-mesh simulations observed through the late-time matter density, the operators show that the emptiest regions retain initial structure about four times finer than the densest, with half of the information surviving to $k\simeq0.9$ and $0.2\,\hMpc$, respectively. The information is also anisotropic: the best-constrained perturbations vary along the slowest-collapse axis of the initial tidal field, with a mean absolute cosine of ${0.93}$ between the two axes, against $0.5$ for random orientation. Observing sparse Poisson tracers instead removes information from underdense regions and can reverse the environmental ordering on large scales. Field-level Fisher information thus connects what can be inferred to the joint effects of physical evolution and observation. The method extends to other high-dimensional inference problems defined by simulations.

\end{abstract}

\maketitle

\section{Introduction}
\label{sec:intro}

Reconstructing the initial conditions of the Universe
from its late-time structure is a central problem
in cosmology. The theory of structure formation,
combined with an observational model, connects the
initial density field to the observed distribution
of matter or galaxies. Field-level inference uses
this connection to infer initial fields compatible
with the data. Bayesian forward modeling and
simulation-based methods increasingly allow both
reconstruction and uncertainty estimation in these
high-dimensional problems
\citep{jasche2013,seljak2017,modi2018,legin2023}.
The resulting reconstructions can be used to construct
digital twins of observed cosmic structure
\citep{mcalpine2025,mcalpine2026} and search
for new physics through constraints on primordial
non-Gaussianity \citep{andrews2026}.

The ability to reconstruct a field raises a further
question: which features does the observation
actually constrain?
Gravitational evolution mixes initial perturbations,
while non-linear collapse can make distinct initial
configurations difficult to distinguish in the
late-time density. The choice of tracer, observational
noise, and incomplete sampling further affect what
can be recovered. Studies of reconstruction
posteriors show how non-linear dynamics and the
available observables shape the recovery of the
initial field \citep{feng2018,triantafyllou2026}.
Different observations can constrain different
aspects of that field, and their sensitivity need
not be uniform across scales or environments.
Understanding this variation would help explain
how the physics of evolution and the observation
process together determine what can be inferred.

The Fisher information matrix provides a natural
description of this sensitivity.
It defines the local geometry of the likelihood,
quantifying how strongly nearby parameter values
can be distinguished on average over possible
observations. As an information metric, the Fisher matrix is widely used in
cosmological survey forecasts \citep{tegmark1997} and has also
been used to evaluate how much information about model parameters
is retained in the power spectrum and higher-order correlations
of a density field \citep{rimes2005,carron2011,pietroni2026}.
Its connection to locally optimal data compression has also
been exploited in cosmology to construct informative summaries
\citep{alsing2018}.

Under a local Gaussian approximation, its inverse
provides a covariance forecast, while its
eigenvectors identify well-constrained and nearly
degenerate combinations of parameters.
Information-geometric methods can use this
structure to identify degeneracies and construct
parameterizations that simplify inference
\citep{makinen2026}.
Beyond cosmology, hierarchies in Fisher
sensitivities have been connected to the emergence
of effective physical descriptions
\citep{machta2013} and to the selective loss of
information under coarse-graining
\citep{raju2018}.
These connections suggest that Fisher information
can help interpret a physical system as well as
forecast parameter constraints.

At the field level, however, this description
is difficult to obtain and interpret.
The physical likelihood may be unavailable,
being defined only implicitly through forward
simulations. Methods drawing on simulation-based inference \citep{cranmer2020}
and score matching \citep{hyvarinen2005,vincent2011,song2019,song2021} provide routes to estimating likelihood scores
in this setting \citep{brehmer2020,khoo2025,sui2025,jiang2025}.
Access to the score does not, however, immediately
provide the Fisher matrix. Direct estimation
requires many simulated observations at each
parameter point to estimate the covariance
of the score \citep{Coulton2023}. Repeating this calculation across
a high-dimensional parameter space is costly.

The matrix itself also grows quadratically
with the number of field parameters:
a field with $64^{3}$ parameters has approximately
$7\times10^{10}$ matrix entries.
Extracting useful physical insights from
such a large set of entries presents a further
challenge. Making field-level information
analysis practical therefore requires an
efficient way to estimate the matrix across
parameter space and a representation that
organizes its information into interpretable
patterns.

In this work, we develop a simulation-based framework
that learns the Fisher matrix as a function of the
parameter field, avoiding a separate covariance
estimate at every parameter point. We represent
the matrix through structured operators that can
be fitted without constructing the dense matrix.
These representations organize the information
by position, scale, and direction, connecting
the geometry of the inference problem to
physically interpretable perturbations. 

We demonstrate the framework through initial-condition
reconstruction from matter-density and sparse-tracer
observations, a controlled setting
in which to investigate how gravitational evolution
and observational sampling shape the information
available about the initial field.
Initially underdense regions retain information
about finer initial structure than overdense
regions, the best-constrained perturbations vary
along the slowest-collapse axis of the initial
tidal field, and sparse sampling can reverse this
environmental ordering on large scales.

The fitting strategy is not specific to this
application: it can be combined with other score
estimators and operator representations to study
different field-level inference problems.
It also offers a route to analyzing more complex
forward models and observation processes, for which
the informative patterns may be difficult to
identify through physical intuition alone.

Section~\ref{sec:fsm} introduces score estimation
and the Fisher-matrix fitting method.
Section~\ref{sec:forward-model} describes the
simulations and inference problem, and
Section~\ref{sec:reconstruction} presents posterior
reconstruction and calibration.
Sections~\ref{sec:fisher} and~\ref{sec:tracers}
examine the information structure for matter-density
and sparse-tracer observations, respectively.
We conclude in Section~\ref{sec:summary}.
\section{Estimating the field-level Fisher matrix}
\label{sec:fsm}

\begin{figure*}[t]
  \centering
  \definecolor{scorec}{RGB}{46,94,150}
\definecolor{fishc}{RGB}{112,66,140}
\begin{tikzpicture}[
    font=\small,
    >={Stealth[length=2.2mm]},
    flow/.style={->, thick, black!75},
    net/.style={draw=#1, fill=#1!7, very thick, rounded corners=3pt,
                minimum width=3.1cm, minimum height=1.45cm, align=center},
    stage/.style={font=\normalsize\bfseries, anchor=base west},
    note/.style={font=\footnotesize, text=black!70, align=center},
]
  \node (tth) at (0, 0)      {$\tth$};
  \node (th)  at (2.6, 0)    {$\bth$};
  \draw[flow] (tth) -- node[below, font=\footnotesize] {$p(\bth\,|\,\tth)$} (th);
  \node[draw=black!75, fill=black!6, thick, minimum width=1.9cm,
        minimum height=0.55cm] (sim) at (2.6, -1.15) {Simulator};
  \node (x) at (2.6, -2.3) {$x$};
  \draw[flow] (th) -- (sim);
  \draw[flow] (sim) -- (x);
  \node[draw=black!75, thick, dashed, rounded corners=3pt, inner sep=7pt,
        fit=(th)(tth)(sim)(x)] (box) {};
  \coordinate (top) at ([yshift=7pt]box.north);
  \node[stage] at (box.west |- top) {1\enspace Training pairs};

  \node[net=scorec] (score) at (6.3, -1.15)
       {Score network\\[3pt] $\hat s(x,\tth,\sigma)$};
  \node[stage] at (score.west |- top) {2\enspace Learn the score};
  \draw[flow] (box.east |- score) -- node[above] {$x,\ \tth$} (score);

  \node[net=fishc] (fish) at (10.9, -1.15)
       {Fisher network\\[3pt] $I_{\phi}(\tth,\sigma)$};
  \node[stage] at (fish.west |- top) {3\enspace Learn the Fisher matrix};
  \draw[flow] (score) -- node[above] {$\hat s$} (fish);

  \node[font=\large] (out) at (14.6, -1.15) {$I(\tth,\sigma)$};
  \draw[->, line width=1.6pt, black!85] (fish) -- (out);

  \coordinate (bus) at (0, -3.55);
  \draw[thick, black!75] (box.south) -- (box.south |- bus)
        -- (fish.south |- bus);
  \draw[flow] (score.south |- bus) -- (score.south);
  \draw[flow] (fish.south |- bus) -- (fish.south);
  \fill[black!75] (score.south |- bus) circle (1.4pt);
  \node[note, anchor=north] at ($(box.south |- bus)!0.5!(fish.south |- bus)$)
       {latent score\enspace
        $\tau=\nabla_{\tth}\log p(\bth\,|\,\tth)$};

  \node[note, anchor=north west] at ([xshift=3pt]score.south)
       {fit $\hat s$ to $\tau$};
  \node[note, anchor=north west] at ([xshift=3pt]fish.south)
       {fit $I_{\phi}$ to $\tau\hat s^{\top}$};
\end{tikzpicture}
  \caption{The method learns the Fisher matrix from simulated pairs without
    evaluating the likelihood. The parameter $\tth$ generates the
    latent field $\bth$, from which the simulator generates the observation
    $x$; the latent score $\tau$ (Eq.~\eqref{eq:latent-score}) is known in
    closed form. A score network fitted to $\tau$ learns the likelihood score
    (Section~\ref{sec:score}), and a Fisher network fitted to
    $\tau\hat s^{\top}$ then learns the Fisher matrix as a function of
    $\tth$ and $\sigma$ (Section~\ref{sec:fim-estimators}). Because the prior of $\bth$ is Gaussian, the same
    pairs are obtained by simulating $\bth$ from its prior and drawing
    $\tth=\bth+\sigma\epsilon$ afterwards.}
  \label{fig:flow}
\end{figure*}
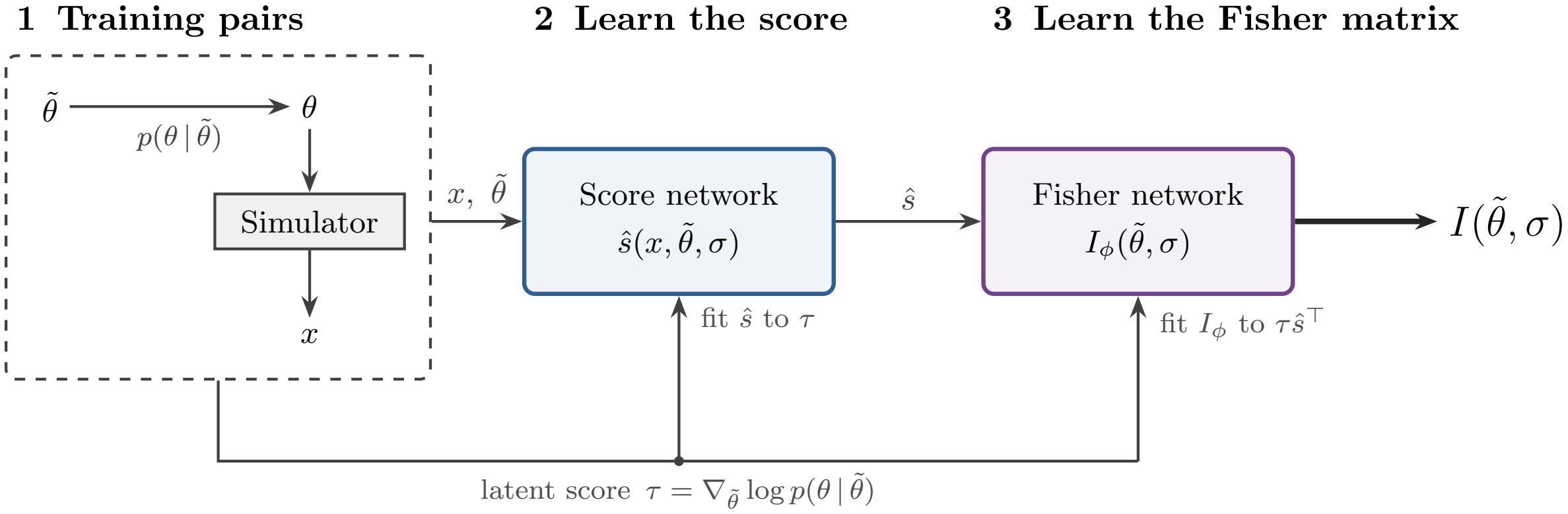

\subsection{Score estimation by Fisher score matching}
\label{sec:score}

Fisher score matching \citep[FSM;][]{sui2025} learns
a likelihood score by exploiting the latent structure
of a forward model.
When the parameters generate a latent state that
in turn generates the observation, the likelihood
score is the posterior expectation of the latent
conditional score.
If this latent score can be evaluated, the
expectation can be learned by regression, without
evaluating the likelihood or differentiating
the simulator.
The first two stages of Figure~\ref{fig:flow}
illustrate this procedure.

For the initial-condition reconstruction considered
here, the parameter $\bth$ is a Gaussian white-noise
field with known prior,
$\bth\sim\mathcal{N}(0,\mathds{1})$.
Starting from simulated pairs $(\bth,x)$, we
introduce an auxiliary corrupted field,
\begin{equation}
  \tth=\bth+\sigma\epsilon,
  \qquad
  \epsilon\sim\mathcal{N}(0,\mathds{1}),
  \label{eq:corruption}
\end{equation}
with $\epsilon$ independent of $(\bth,x)$,
so that $\tth$ and $x$ are conditionally
independent given $\bth$:
$\tth\leftarrow\bth\rightarrow x$.
The same joint distribution can also be viewed
as the Markov chain $\tth\rightarrow\bth\rightarrow x$,
with $\tth$ treated as the parameter and $\bth$
as the latent state.
This interpretation allows us to apply FSM
to the existing simulated pairs.

The known Gaussian prior makes the latent
conditional distribution analytic.
Applying Bayes' theorem gives
\begin{equation}
  p(\bth|\tth,\sigma)
  =
  \mathcal{N}\!\left(
    \frac{\tth}{1+\sigma^{2}},
    C\mathds{1}
  \right),
  \qquad
  C\equiv\frac{\sigma^{2}}{1+\sigma^{2}}.
  \label{eq:latent-kernel}
\end{equation}
The likelihood of the augmented model is therefore
\begin{equation}
  p(x|\tth,\sigma)
  =
  \int p(x|\bth)\,
  p(\bth|\tth,\sigma)\,d\bth,
  \label{eq:smoothed-likelihood}
\end{equation}
which averages the physical likelihood over
the Gaussian neighborhood defined by
Eq.~\eqref{eq:latent-kernel}.
If nuisance parameters are drawn internally
by the simulator, $p(x|\bth)$ is already
marginalized over them and the construction
is unchanged.

The analytic latent conditional supplies
the score
\begin{equation}
  \tau
  \equiv
  \nabla_{\tth}\log p(\bth|\tth,\sigma)
  =
  \frac{1}{\sigma^{2}}
  \left(
    \bth-\frac{\tth}{1+\sigma^{2}}
  \right).
  \label{eq:latent-score}
\end{equation}
The FSM identity established in \citet{sui2025}
relates this quantity to the likelihood score:
\begin{equation}
  \begin{aligned}
    s(x,\tth,\sigma)
    &\equiv
    \nabla_{\tth}\log p(x|\tth,\sigma) \\
    &= \E\!\left[
      \tau\,\middle|\,x,\tth,\sigma
    \right].
  \end{aligned}
  \label{eq:s-def}
\end{equation}
Thus, although the likelihood score cannot
be evaluated directly, it is the conditional
expectation of a known regression target.

We estimate this expectation with a network
$\hat s(x,\tth,\sigma)$ trained to minimize
\begin{equation}
  \mathcal{L}_{\mathrm{score}}
  =
  \E\!\left[
    \sigma^{2}(1+\sigma^{2})
    \big\lVert
      \hat s(x,\tth,\sigma)-\tau
    \big\rVert^{2}
  \right].
  \label{eq:target}
\end{equation}
The expectation is over simulated pairs
$(\bth,x)$, a fresh corruption for each pair,
and corruption levels drawn over a range
of $\sigma$.
The weight normalizes each component of
the target to unit variance at every level.
The population minimizer is the conditional
expectation in Eq.~\eqref{eq:s-def}, so
the network learns the likelihood score
of the augmented model.

This regression also has a denoising
score-matching interpretation
\citep{vincent2011,song2019,song2021}.
Conditional denoising learns the posterior
score $\nabla_{\tth}\log p(\tth|x,\sigma)$,
from which the likelihood score follows
by subtracting the prior score:
\begin{equation}
  \begin{aligned}
    s(x,\tth,\sigma)
    &=
    \nabla_{\tth}\log p(\tth|x,\sigma) \\
    &\quad-
    \nabla_{\tth}\log p(\tth|\sigma).
  \end{aligned}
  \label{eq:score-decomposition}
\end{equation}
Here the corrupted-field prior is Gaussian,
with analytic score
$\nabla_{\tth}\log p(\tth|\sigma)
=-\tth/(1+\sigma^{2})$,
so the likelihood and posterior scores
determine each other.
We adopt the FSM interpretation for its broader
applicability to models without an analytic prior
score and its natural extension to Fisher-matrix
estimation, which we introduce next.

\subsection{Fitting the Fisher matrix}
\label{sec:fim-estimators}

The Fisher information matrix of a likelihood $p(x|\bth)$ is
\begin{equation}
  I(\bth)
  =
  \E_{x|\bth}\!\left[
    \nabla_{\bth}\log p(x|\bth)\,
    \nabla_{\bth}\log p(x|\bth)^{\top}
  \right].
\end{equation}
It describes how the observation constrains perturbations
of the parameter field. For a unit pattern $u$, the Fisher
information about its amplitude is $u^{\top}Iu$; the leading
and trailing eigenvectors identify the patterns to which
the observation is most and least sensitive.

The regression principle used to learn the score also
provides a way to fit the Fisher matrix. For the likelihood
constructed above, we represent its Fisher matrix
$I(\tth,\sigma)$ by a symmetric operator
$I_{\phi}(\tth,\sigma)$ with network parameters $\phi$. Given the exact likelihood score
$s$, we train this operator by minimizing
\begin{equation}
  \mathcal{L}_{\mathrm{MSE}}(\phi)
  =
  \frac{1}{N^{3}}\,
  \E\!\left[
    \big\lVert I_{\phi}-\tau s^{\top}\big\rVert_F^{2}
  \right],
  \label{eq:fisher-mse}
\end{equation}
where $\lVert\cdot\rVert_F$ denotes the Frobenius norm
and $N^{3}$ is the number of grid cells.
The expectation is over the same simulated pairs,
corruptions and corruption levels as in
Eq.~\eqref{eq:target}. Minimizing this loss recovers
the Fisher matrix, as shown in Appendix~\ref{app:fit}.

In practice, we substitute the trained score model
$\hat s$ for $s$ and hold it fixed during Fisher
training. Expanding the squared error and dropping
the term independent of $\phi$ gives
\begin{equation}
  \mathcal{L}(\phi)
  =
  \frac{1}{N^{3}}\,
  \E\!\left[
    \big\lVert I_{\phi}\big\rVert_F^{2}
    -2\,\tau^{\top}I_{\phi}\hat s
  \right].
  \label{eq:frob-loss}
\end{equation}
The third stage of Figure~\ref{fig:flow}
illustrates this fitting procedure.

For a field on an $N^{3}$ grid, the Fisher matrix
has $N^{3}\times N^{3}$ entries at every
$(\tth,\sigma)$.
Explicitly representing the matrix and evaluating
the matrix mean squared error are therefore
impractical.
The expanded objective avoids constructing
the outer-product target $\tau\hat s^{\top}$:
the cross term requires only the action of
$I_{\phi}$ on $\hat s$, followed by an inner
product with $\tau$. To make the remaining computation tractable,
we represent $I_{\phi}$ as a structured operator
parameterized by a neural network, with symmetry
and positive semi-definiteness enforced by construction.
We choose representations for which both the
operator's action on a vector and its squared
Frobenius norm can be evaluated without forming
the dense matrix.
The representation also determines which aspects
of the information can be resolved, making
its choice part of the physical interpretation.
We introduce the representations in
Section~\ref{sec:fisher} and describe their
computational implementation in
Appendix~\ref{app:fit}.

\subsection{Smoothing and the information fraction}
\label{sec:information-fraction}

We estimate the likelihood score by introducing parameter
corruption. As Eq.~\eqref{eq:smoothed-likelihood} shows,
this replaces the physical likelihood by its Gaussian
average, so the learned score is that of a smoothed
likelihood. For Fisher-matrix estimation, this smoothing
also places an upper bound on the information.
The bound follows from the data-processing inequality
for Fisher information \citep{Zamir1998}.

Consider the Markov chain
$\tth\rightarrow\bth\rightarrow x$.
We can treat either $x$ or $\bth$ as the observation
and ask how much Fisher information it carries about
the same parameter $\tth$. Observing $x$ gives the
matrix $I(\tth,\sigma)$ estimated above. Observing
$\bth$ directly gives the Fisher matrix
$I_{\bth}(\tth,\sigma)$ of the Gaussian conditional
distribution $p(\bth|\tth)$.
Since $x$ is generated from $\bth$ alone, the
data-processing inequality gives
\begin{equation}
  I(\tth,\sigma)\preceq I_{\bth}(\tth,\sigma).
\end{equation}
In other words, $x$ cannot carry more Fisher information about
$\tth$ than observing the latent field $\bth$ exactly.

This upper bound is known exactly. The Gaussian
$p(\bth|\tth)$ has mean $\tth/(1+\sigma^{2})$ and
covariance $C\mathds{1}$, with
$C=\sigma^{2}/(1+\sigma^{2})$, so
\begin{equation}
  I\preceq I_{\max}\,\mathds{1},
  \qquad
  I_{\max}\equiv\frac{1}{\sigma^{2}(1+\sigma^{2})}.
  \label{eq:bound}
\end{equation}
Here $\preceq$ denotes the positive semidefinite
ordering. The bound holds for any forward model
satisfying the Markov chain above and guarantees
finite Fisher information at every non-zero $\sigma$.

We therefore normalize the Fisher matrix by its bound,
\begin{equation}
  \Jn\equiv\frac{I}{I_{\max}},
  \qquad
  0\preceq\Jn\preceq\mathds{1}.
  \label{eq:f-def}
\end{equation}
The information associated with any unit pattern
then lies between zero and one, expressed as a
fraction of the Fisher information that a direct
observation of the initial field would provide.
We refer to these normalized values as
\emph{information fractions}.

The matrix depends on the corruption level $\sigma$,
which sets the width of the Gaussian averaging kernel.
As $\sigma\to0$, it approaches the true Fisher
matrix of the physical likelihood.

\section{Application: the initial conditions of a particle-mesh simulation}
\label{sec:forward-model}

As an application of the method, we consider
reconstructing cosmological initial conditions
from the late-time matter density.
We define the forward model using FastPM simulations \citep{feng2016}.
This section describes the simulation setup,
the inference problem, and how we train the
score and Fisher networks for this application.

\subsection{Simulations and observables}
\label{sec:simulations}

Each simulation begins with a Gaussian white-noise field
$\bth_\star$ on a $128^3$ grid in a periodic box of side
$L=128\,h^{-1}\mathrm{Mpc}$. Independently of this field,
we draw the cosmological parameters from
\begin{equation}
  \Omega_m\sim\mathcal{U}[0.25,0.35],
  \qquad
  \sigma_8\sim\mathcal{U}[0.75,0.85].
\end{equation}
We assume a flat $\Lambda$CDM cosmology with
$\Omega_b=0.049$, $h=0.6711$, and $n_s=0.9624$.

For each realization, we compute the linear matter power
spectrum $P(k)$ with CAMB \citep{lewis2000} and construct
the initial density field by rescaling the Fourier modes
of $\bth_\star$,
\begin{equation}
  \hat\delta_{\mathrm{IC}}(\mathbf{k})
  =
  \sqrt{\frac{P(k)}{L^3}}\,
  \hat{\bth}_\star(\mathbf{k}),
  \qquad k=|\mathbf{k}|.
  \label{eq:colour}
\end{equation}
We evolve these initial conditions with FastPM
\citep{feng2016}, following $128^3$ particles on a
$256^3$ force mesh from $z=127$ to $z=0$ in $20$ time steps.

For inference, we downsample the initial white-noise field
$\bth_\star$ to a $64^3$ grid and denote the resulting
field by $\bth$. The observation is the late-time
matter-density contrast on the same grid,
\begin{equation}
  x=\delta(z=0),
  \label{eq:observation}
\end{equation}
obtained by cloud-in-cell assignment of the evolved
particles. The grid spacing is $2\,h^{-1}\mathrm{Mpc}$,
with a Nyquist wavenumber of $k_{\mathrm{Ny}}=1.57\,\hMpc$
along each axis.

For input to the networks, we floor $1+\delta$ at $10^{-6}$,
take its logarithm, and standardize the resulting field.
The dataset comprises $10\,000$ independent realizations,
with $9\,000$ used for training and $1\,000$ held out for
validation and evaluation.

\subsection{The inference problem}
\label{sec:inference-problem}

The inference problem is to recover the Gaussian
white-noise field $\bth\in\mathbb{R}^{64^{3}}$ from
the observation $x$ defined in Eq.~\eqref{eq:observation}.
This parameterization gives a standard Gaussian prior,
$\bth\sim\mathcal{N}(0,\mathds{1})$, independent of
cosmology.

The cosmological parameters $c=(\Omega_m,\sigma_8)$
are drawn independently of $\bth$ from their prior
and are not supplied to the networks. The likelihood
for this problem is therefore the marginal
\begin{equation}
  p(x|\bth)
  =
  \int p(x|\bth,c)\,p(c)\,dc.
  \label{eq:marginal-lik}
\end{equation}

The corresponding physical likelihood score and
Fisher matrix are
\begin{align}
  s_{\mathrm{phys}}(x,\bth)
  &= \nabla_{\bth}\log p(x|\bth), \\
  I_{\mathrm{phys}}(\bth)
  &= \E_{x|\bth}\!\left[
    s_{\mathrm{phys}}s_{\mathrm{phys}}^{\top}
  \right].
\end{align}
Adding the prior score to the likelihood score gives
the posterior score,
\begin{equation}
  \nabla_{\bth}\log p(\bth|x)
  =
  s_{\mathrm{phys}}(x,\bth)
  +\nabla_{\bth}\log p(\bth),
\end{equation}
which enables posterior sampling of the initial field.
The Fisher matrix provides a complementary information
view of the reconstruction problem: it describes how
strongly different patterns of the initial field are
constrained by the observation. Relating these patterns
to the structures they form offers a physical
interpretation of the reconstruction.

\subsection{Networks and training}
\label{sec:network}

Training proceeds in two stages. We first train the score
network to estimate the likelihood score of the smoothed
forward model. The network takes the observation $x$, the
corrupted initial field $\tth$, and the corruption level
$\sigma$ as inputs. We fit its prediction $\hat s(x,\tth,\sigma)$
to the analytic target $\tau$ by minimizing the loss in
Eq.~\eqref{eq:target}.

We then hold the score network fixed and use its predictions
together with $\tau$ to fit the Fisher matrix using the loss
in Eq.~\eqref{eq:frob-loss}. Since the Fisher matrix is an
average over observations at fixed $(\tth,\sigma)$, each Fisher
network takes only $\tth$ and $\sigma$ as inputs. We train a
separate network for each structured representation described
in Section~\ref{sec:fisher}. Each network's outputs define an
operator that is symmetric and positive semidefinite by
construction.

The score and Fisher networks are three-dimensional
U-Nets with periodic boundaries, conditioned on
$\sigma$.
Training uses the $9\,000$ simulation realizations,
with $\sigma$ drawn log-uniformly on $[0.1,3]$
and a fresh corruption generated for each example.
We augment the data with random rotations and
reflections of the cubic grid and periodic
translations, applied consistently to the
observation and initial field.
These transformations preserve the statistical
symmetries of the prior and forward model.

Network checkpoints are selected using validation
realizations, and the reported results are evaluated
on separate held-out realizations.
Architecture and optimization details are given
in Appendix~\ref{app:training}.
\section{Initial-condition reconstruction}
\label{sec:reconstruction}

We use the learned likelihood score to reconstruct the initial
field from the late-time matter density. Adding the analytic
prior score gives an estimate of the posterior score, which
we use to draw samples of the initial field. We assess how
accurately the posterior mean recovers the true field and how
well the posterior uncertainties are calibrated. These tests
also provide a check on the learned score used in the Fisher
analysis of Section~\ref{sec:fisher}.

\subsection{Posterior sampling}
\label{sec:langevin}

We draw approximate posterior samples using a predictor--corrector
sampler for the reverse corruption process
\citep{song2019,song2021}.
At corruption level $\sigma$, the target is the smoothed
posterior $p(\tth|x)\propto p(x|\tth)\,p(\tth)$.
Since the corrupted field has prior
$\tth\sim\mathcal{N}(0,(1+\sigma^{2})\mathds{1})$,
its posterior score is
\begin{equation}
  \nabla_{\tth}\log p(\tth|x)
  \;\simeq\;
  \hat s(x,\tth,\sigma)
  -\frac{\tth}{1+\sigma^{2}}
  \;\equiv\;
  \hat s_{\mathrm{post}}(x,\tth,\sigma).
  \label{eq:posterior-score}
\end{equation}
The approximation comes from the learned likelihood score.
The cosmological parameters are integrated out through
the marginal likelihood in Eq.~\eqref{eq:marginal-lik}.
As $\sigma$ decreases, the smoothed posterior approaches
the posterior of the initial field, $p(\bth|x)$.

The chains are initialized from the corrupted prior at
$\sigma=3$ and evolved along a logarithmic ladder of
$200$ corruption levels, ending at $\sigma=0.1$.
The predictor advances each chain from $\sigma_i$ to
$\sigma_{i+1}$:
\begin{equation}
  \begin{gathered}
    \tth \leftarrow \tth
    +\Delta_i\,\hat s_{\mathrm{post}}(x,\tth,\sigma_i)
    +\sqrt{\Delta_i}\,\eta,
    \\
    \Delta_i=\sigma_i^2-\sigma_{i+1}^2,
    \qquad
    \eta\sim\mathcal{N}(0,\mathds{1}).
  \end{gathered}
  \label{eq:predictor}
\end{equation}
Each predictor step is followed by three Langevin corrector
updates at $\sigma=\sigma_{i+1}$,
\begin{equation}
  \tth \leftarrow \tth
  +\alpha\sigma^2\,\hat s_{\mathrm{post}}(x,\tth,\sigma)
  +\sqrt{2\alpha\sigma^2}\,\eta,
  \label{eq:langevin}
\end{equation}
with $\alpha=0.02$ and an independent Gaussian noise field
for every update. The correctors improve agreement with
the target distribution at each level.

The sampler stops at $\sigma=0.1$, so its terminal target
is the smoothed posterior $p(\tth|x,\sigma)$, obtained by
convolving $p(\bth|x)$ with
$\mathcal{N}(0,\sigma^2\mathds{1})$. For a Fourier component
with posterior variance $v(k)$, the residual corruption
preserves the mean and increases the variance to
$v(k)+\sigma^2$. This broadening is most important on large
scales, $k\lesssim0.3\,\hMpc$, where the initial field is
tightly constrained. At $k<0.2\,\hMpc$, for example, the
added variance $\sigma^2=0.01$ is about five times the
posterior variance, $v(k)\simeq0.002$.

To remove this broadening, we rescale each chain's
fluctuation about the ensemble mean, mode by mode, by the
ratio of the target and terminal standard deviations,
\begin{equation}
  \tth_{\mathbf{k}}\leftarrow
  \bar{\tth}_{\mathbf{k}}
  +\left(\tth_{\mathbf{k}}-\bar{\tth}_{\mathbf{k}}\right)
  \sqrt{\frac{v(k)}{v(k)+\sigma^2}},
  \label{eq:variance-correction}
\end{equation}
where $\bar{\tth}_{\mathbf{k}}$ is the mean over chains.
The rescaling preserves the ensemble mean and is exact for a
Gaussian posterior. We apply it to all Fourier modes, but it
departs from unity only on large scales, where the modes lie
in the near-linear regime and the posterior is close to
Gaussian. Where $v(k)\gg\sigma^2$, it leaves the chains
essentially unchanged. We estimate $v(k)$ by subtracting
$\sigma^2$ from the variance across chains and averaging
within wavenumber shells and over held-out realizations.

For each of $20$ held-out realizations, we run $32$
independent chains. Their ensemble provides the posterior
mean and standard deviation, and each corrected chain
endpoint provides an approximate posterior draw.

\subsection{Reconstruction accuracy}
\label{sec:recon-quality}

\begin{figure*}[t]
  \centering
  \includegraphics[width=\linewidth]{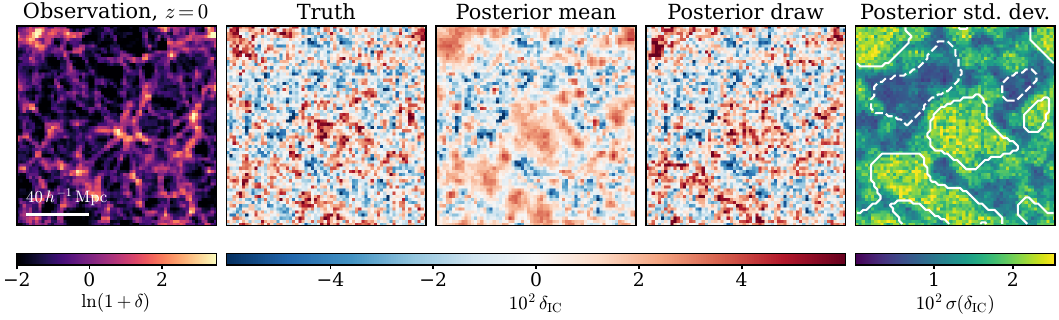}
  \caption{The posterior recovers the large-scale initial structure, and its
    uncertainty is largest in initially overdense regions. The panels show one
    held-out realization ($\Omega_{m}=0.330$, $\sigma_{8}=0.768$) on a slice of
    one cell thickness. From left: the observed density at $z=0$; the true initial
    density; the posterior mean and a single posterior draw, on the same color
    scale as the truth; and the posterior standard deviation. White contours
    enclose the initially densest (solid) and emptiest (dashed) $20\,\%$ of the
    volume, after smoothing the true initial density with a Gaussian of width
    $8\,h^{-1}\mathrm{Mpc}$.}
  \label{fig:recon-seed}
\end{figure*}

To assess reconstruction accuracy, we convert both the true
white-noise field and the posterior draws to initial density
fields using the linear power spectrum of each realization,
as in Eq.~\eqref{eq:colour}. Figure~\ref{fig:recon-seed} shows the reconstruction of one
held-out realization. The posterior mean and individual draws
reproduce the large-scale structures of the true initial field.
On smaller scales, the draws differ in their fine structure,
while the posterior mean is smooth, indicating that these
features remain uncertain.
The posterior standard deviation shows how this uncertainty
varies across the volume: it is largest in regions that are
initially overdense and later collapse.

\begin{figure*}[t]
  \centering
  \includegraphics[width=\linewidth]{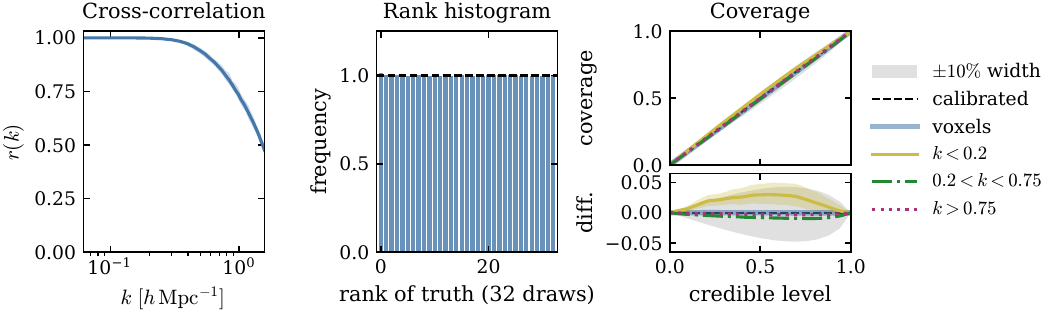}
  \caption{Reconstruction statistics over $20$ held-out realizations with $32$
    chains each. Left: cross-correlation coefficient of the posterior mean with
    the true initial field, with the band spanning the 16th--84th percentiles over
    realizations. Middle: histogram of the rank of the true value among the $32$
    draws in each voxel, normalized so that a calibrated posterior gives unity.
    Right: coverage of the truth by central credible intervals, for the voxels and
    for the Fourier modes of the white-noise field in three ranges of
    wavenumber, computed from the same ranks, and below, its difference from the
    credible level; the gray region spans Gaussian posteriors whose draws are up
    to $10\,\%$ too narrow or too wide, and the shaded band for $k<0.2\,\hMpc$
    spans the 16th--84th percentiles under resampling of the realizations.}
  \label{fig:recon-summary}
\end{figure*}

We quantify the agreement between the posterior mean and
the true initial density through their cross-correlation
coefficient in shells of wavenumber,
\begin{equation}
  r(k)
  =
  \frac{P_{\times}(k)}
  {\sqrt{P_{\mathrm{true}}(k)\,P_{\mathrm{rec}}(k)}},
  \label{eq:cross-corr}
\end{equation}
where $P_{\times}$ is their cross-power spectrum, and
$P_{\mathrm{true}}$ and $P_{\mathrm{rec}}$ are the power
spectra of the truth and posterior mean, respectively.
This normalization makes $r(k)$ insensitive to an overall
rescaling of the reconstructed amplitudes within each shell.

The left panel of Figure~\ref{fig:recon-summary} shows the
cross-correlation between the posterior mean and the true
initial density, averaged over $20$ held-out realizations.
The correlation reaches $r=0.999$ at $k<0.2\,\hMpc$ and
decreases towards smaller scales, falling below $0.9$ at
$k=0.60\,\hMpc$ and below $0.5$ at $k=1.52\,\hMpc$.

The reconstruction thus reveals both the loss of small-scale
information and its variation across the volume.
Posterior uncertainties provide a useful view of this loss,
but estimating them requires an ensemble of samples for each
observation, and their precision is limited by the ensemble
size. In Section~\ref{sec:fisher}, we use the Fisher matrix
to obtain a more detailed picture of the information loss,
with a trained model that can be evaluated for any initial
field without posterior sampling.

\subsection{Calibration}
\label{sec:calibration}

The cross-correlation measures reconstruction accuracy, while
calibration tests whether the inferred uncertainties agree with
the reconstruction errors.
Assessing calibration voxel by voxel is challenging for a
$64^3$ field for two reasons. First, it requires an ensemble
of posterior samples for each of many held-out realizations,
which is costly because each draw is a full three-dimensional
field. Second, it yields $64^3$ separate calibration tests,
one for each voxel. As a practical test, we pool
results across the volume to assess calibration in aggregate.

We use the rank statistic of \citet{talts2018}. For each of
the $20$ held-out realizations, we rank the true white-noise
value in each voxel among the posterior samples. The histogram
obtained by pooling these ranks over voxels and realizations
is nearly uniform, close to the ideal case, as shown in the
middle panel of Figure~\ref{fig:recon-summary}. From the same
ranks, we estimate the coverage curve. The resulting curve
closely follows the diagonal, where empirical coverage equals
the nominal credible level, as shown in the right panel of
Figure~\ref{fig:recon-summary}.

The voxel statistics are dominated by the numerous small-scale
modes. To
assess calibration across scales, we also compute ranks for
Fourier components of the white-noise field and pool them
within three wavenumber ranges. The results are shown in the
right panel of Figure~\ref{fig:recon-summary}. At
$k>0.75\,\hMpc$, the coverage curve again tracks the diagonal.
At $0.2<k<0.75\,\hMpc$, it lies slightly below the diagonal
over most of the range, indicating mild undercoverage. The
largest deviation from the diagonal occurs on the largest
spatial scales ($k<0.2\,\hMpc$), where the curve lies slightly
above it, indicating conservative credible intervals. One
possible explanation is that large-scale modes are outnumbered
by small-scale modes, which may make their scores harder to
learn accurately. Overall, the posterior is well calibrated in aggregate.
\section{The Fisher matrix of the initial conditions}
\label{sec:fisher}

In Section~\ref{sec:reconstruction}, we used the learned
score to sample the posterior of the initial field.
The reconstructions indicate that small-scale features
and regions of high initial density are less well
constrained by the late-time observation.
Here we use the Fisher matrix to examine this information
loss in greater detail.
The Fisher matrix describes the local geometry of the
likelihood: it quantifies how strongly the observation
distinguishes different perturbations of the initial field.
This geometry reflects the gravitational evolution and
observation process encoded in the forward model.
Its quantitative structure therefore provides a way to
investigate the physical processes that preserve or
remove information about the initial conditions.

Using the method introduced in Section~\ref{sec:fsm},
we learn the Fisher matrix from the same simulation
dataset used to train the score model.
Once trained, each Fisher network takes only the initial
field and the corruption level as inputs, allowing the
information structure to be evaluated without generating
observations or drawing posterior samples.
We evaluate the networks on held-out realizations and
compare the learned information structure with the
physical properties of the initial field.

\begin{figure*}[t]
  \centering
  \includegraphics[width=\linewidth]{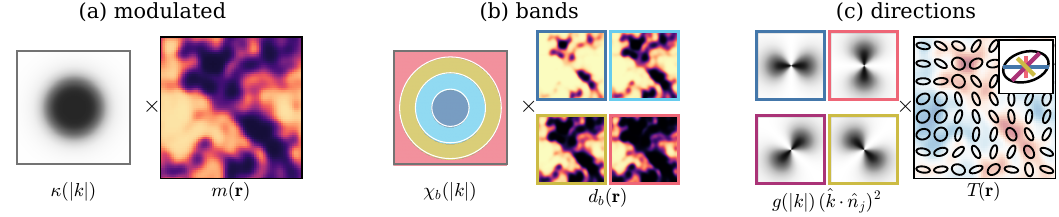}
  \caption{The three structured representations of the Fisher matrix resolve
    how its information depends on position and scale (a), how that scale
    dependence varies with position (b), and how it depends on direction (c).
    Each pairs Fourier-space filters (left) with real-space maps (right),
    drawn in two dimensions.
    (a) Modulated form (Section~\ref{sec:separable}): one spectrum $\kappa(|k|)$, rescaled at each position
    by $m(\mathbf{r})$. (b) Band form (Section~\ref{sec:bands}): disjoint bands $\chi_{b}$, each with its
    own map $d_{b}(\mathbf{r})$, framed in the color of its band.
    (c) Direction form (Section~\ref{sec:orientation}): one orientation filter
    $g(|k|)\,(\hat k\cdot\hat n_{j})^{2}$ for each axis and diagonal of the
    grid, each with its own map; at each position the maps combine into the
    orientation tensor
    $T(\mathbf{r})=\sum_{j}d_{j}(\mathbf{r})\,\hat n_{j}\hat n_{j}^{\top}$,
    drawn as an ellipse whose long axis is the information axis. Inset: the four
    directions, weighted by their maps, add up to one ellipse. All fields are
    illustrative.}
  \label{fig:construction}
\end{figure*}

The field-level Fisher matrix is too large to represent
explicitly. We therefore fit structured operators that
probe the information associated with different patterns
of perturbation. The chosen representation determines
which aspects of the information can be resolved.
We examine three representations, illustrated in
Figure~\ref{fig:construction}.
The modulated form describes the dependence on position
and scale through a spatial amplitude map and a shared
spectrum (Section~\ref{sec:separable}).
The band form allows the scale dependence to vary with
position by assigning a separate map to each Fourier band
(Section~\ref{sec:bands}).
The direction form resolves anisotropy through maps
associated with different wavevector orientations
(Section~\ref{sec:orientation}).

Each representation provides an interpretable view of the
same underlying Fisher matrix, with the best approximation
within its family as the target of the fit.
 In
Appendix~\ref{app:known-answer} we validate the method on a
linear Gaussian model whose Fisher matrix is known exactly.
Throughout this section we show results at $\sigma=0.1$,
the lowest corruption level used in the main analysis.
Appendix~\ref{app:sigma} further discusses how the results
change with the corruption level.

\subsection{Information in real and Fourier space}
\label{sec:separable}

We first ask how the information depends on position and
scale. A Fisher matrix that is diagonal in real space can assign
a different weight to each position, but its Fourier-space
diagonal is constant. The converse holds for a matrix
diagonal in Fourier space. To describe both spatial and
scale dependence, we introduce a spatial modulation of
a shared spectral operator:
\begin{equation}
  \begin{gathered}
    \Jn = M^{1/2}KM^{1/2}, \\[2pt]
    M=\mathrm{diag}\big(m(\mathbf{r})\big), \quad
    K=F^{H}\mathrm{diag}\big(\kappa(|k|)\big)F,
  \end{gathered}
  \label{eq:modconv}
\end{equation}
where $F$ is the discrete Fourier transform,
$0<m(\mathbf{r})<1$, and $0\leq\kappa(k)\leq1$,
with $\kappa$ normalized to a maximum of one.
We call this the modulated form.
The operator $K$ describes a shared spectral dependence,
while $M^{1/2}$ weights the field spatially before and
after applying $K$.
The map $m(\mathbf{r})$ therefore describes the spatial
modulation of the information, with $m=1$ corresponding
to no attenuation relative to the shared spectral operator.
The normalization of $\kappa$ fixes the relative scaling
of the two factors.

\begin{figure*}[t]
  \centering
  \includegraphics[width=\linewidth]{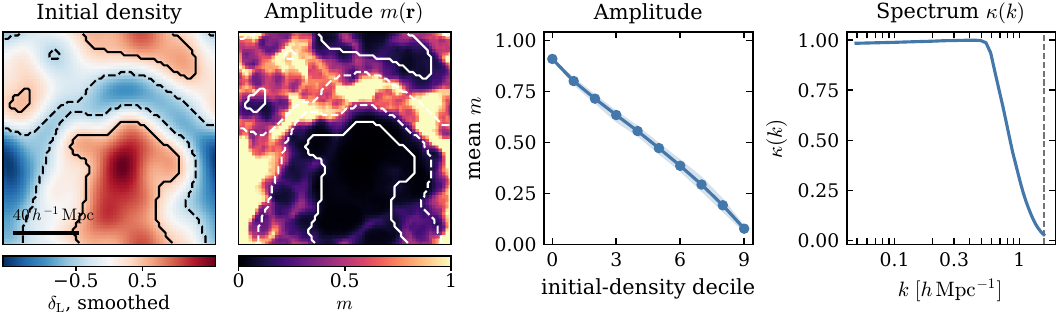}
  \caption{In the modulated form ($\sigma=0.1$), the information decreases
    with initial density and towards small scales.
    From left: the linear density $\delta_{\mathrm{L}}$
    extrapolated to $z=0$ on a slice of one held-out
    realization, smoothed over $8\,h^{-1}\mathrm{Mpc}$,
    with contours enclosing proto-voids (the emptiest
    $20\,\%$ of the volume, dashed) and proto-halos
    (the densest $20\,\%$, solid); the amplitude map
    $m(\mathbf{r})$ on the same slice, high in proto-voids
    and low in proto-halos; the mean amplitude
    in each initial-density decile; and the shared
    spectrum $\kappa(k)$, shown up to the Nyquist
    wavenumber $k_{\mathrm{Ny}}$ (dashed). Bands span the 16th--84th
    percentiles over realizations.}
  \label{fig:modconv-map}
\end{figure*}

Figure~\ref{fig:modconv-map} shows the learned spatial
amplitude map and shared spectrum.
To interpret the learned maps, we compare them with the
true initial density of each realization.
We smooth the linear density with a Gaussian of width
$8\,h^{-1}\mathrm{Mpc}$ and divide the volume into ten
equal-volume density deciles, with decile $0$ being
the emptiest.
The underdense regions tend to expand, while the
overdense regions tend to collapse.
For the visual comparison, we mark the emptiest and
densest $20\,\%$ of the volume, which we refer to as
proto-voids and proto-halos, respectively.

The learned amplitude decreases systematically with
initial density.
It is high in proto-voids and low in proto-halos,
with its mean falling monotonically from ${0.91}$
in the emptiest decile to ${0.08}$ in the densest. This mirrors the posterior standard deviation in
Figure~\ref{fig:recon-seed}, which is largest in
initially overdense regions.
The shared spectrum remains close to one up to
$k\simeq0.6\,\hMpc$ and then decreases steeply,
reaching ${0.33}$ at $k=1\,\hMpc$ and ${0.11}$
at $k=1.3\,\hMpc$.
The two factors thus reveal both an environmental
dependence of the information and a suppression
towards small scales. 

The modulated form nevertheless imposes a shared
spectral shape: it has one spatial amplitude map
rather than independent maps for different scales.
It therefore cannot resolve how information on different scales survives in different environments. 
To resolve this distinction, we next allow different
Fourier bands to have their own spatial maps.

\subsection{Scale dependence of the information}
\label{sec:bands}

We now ask how the spatial distribution of information
changes with scale.
To resolve this dependence, we divide Fourier space
into $B=7$ fixed, non-overlapping bands and assign
each band its own spatial map:
\begin{equation}
  \begin{gathered}
    \Jn = \sum_{b=1}^{B} W_bD_bW_b, \\[2pt]
    W_b=F^{H}\mathrm{diag}\big(\chi_b(|k|)\big)F,
    \quad
    D_b=\mathrm{diag}\big(d_b(\mathbf r)\big),
  \end{gathered}
  \label{eq:bands}
\end{equation}
where $\chi_b$ is the indicator function of band $b$
and $0<d_b(\mathbf r)<1$.
Each $W_b$ projects a perturbation into one band,
and $D_b$ supplies its spatial weighting.
For a unit perturbation $u$, the fitted information
fraction is
\begin{equation}
  u^{\top}\Jn u
  =
  \sum_b\sum_{\mathbf r}
  d_b(\mathbf r)\,
  \big|(W_bu)(\mathbf r)\big|^2.
  \label{eq:band-information}
\end{equation}
Each map thus describes how the information about
perturbations within one Fourier band is distributed
across the volume. We refer to $d_b(\mathbf r)$ as
information-fraction maps.
Comparing the maps across bands reveals how the
scale dependence of the information varies with
environment. The band filters are fixed, so only
the spatial maps are learned.

\begin{figure*}[t]
  \centering
  \includegraphics[width=\linewidth]{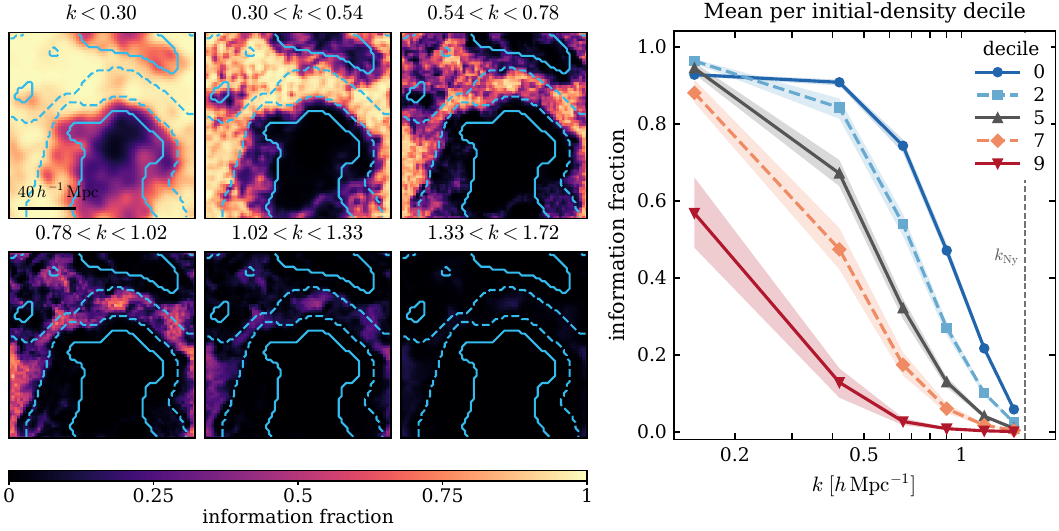}
  \caption{In the band form ($\sigma=0.1$), underdense
    regions retain information about finer initial
    structure than overdense regions, with the contrast
    growing towards small scales.
    Left: the information-fraction map in each band,
    labeled by its range in $h\,\mathrm{Mpc}^{-1}$,
    on the slice of Figure~\ref{fig:modconv-map}
    and with its proto-void (dashed) and
    proto-halo (solid) contours.
    Right: the mean information fraction at the
    band centers for five initial-density deciles,
    from the emptiest (blue) to the densest (red),
    over $24$ held-out realizations; bands span the
    16th--84th percentiles over realizations.
    The seventh band, which contains only the corners
    of the Fourier grid beyond the Nyquist wavenumber
    $k_{\mathrm{Ny}}$ (dashed), is not shown.}
  \label{fig:band-maps}
\end{figure*}

Figure~\ref{fig:band-maps} shows the learned maps
in each band (left) and their mean in each
initial-density decile (right).
On large scales, most of the information is retained
throughout the volume: in the lowest band,
the mean information fraction is ${0.94}$ in the
emptiest $20\,\%$ and ${0.68}$ in the densest
$20\,\%$.
Towards smaller scales, the information becomes
increasingly concentrated in underdense regions.
In the band around $k\simeq0.9\,\hMpc$,
proto-voids retain ${41}\,\%$ of the information,
compared with ${2}\,\%$ in proto-halos.

The scale at which the information declines
therefore depends on environment.
The information fraction falls to one half near
$k\simeq0.9\,\hMpc$ in the emptiest decile
and near $k\simeq0.2\,\hMpc$ in the densest.
The corresponding half-information wavelength
is about four times larger in the densest regions.
The band form thus reveals that most large-scale
information survives throughout the volume,
while the transition to poorly constrained
small-scale structure occurs at a scale that
varies with environment.

This pattern is consistent with the physical
picture of gravitational collapse \citep{bernardeau2002}.
Initially overdense regions become non-linear
and undergo shell crossing earlier, making their
initial small-scale structure harder to distinguish
in the late-time density field \citep{pichon1999, pueblas2009}.
Underdense regions preserve information about
finer initial features.
The learned maps recover this environmental
dependence without imposing a model of collapse
on the Fisher fit.

\begin{figure*}[t]
  \centering
  \includegraphics[width=\linewidth]{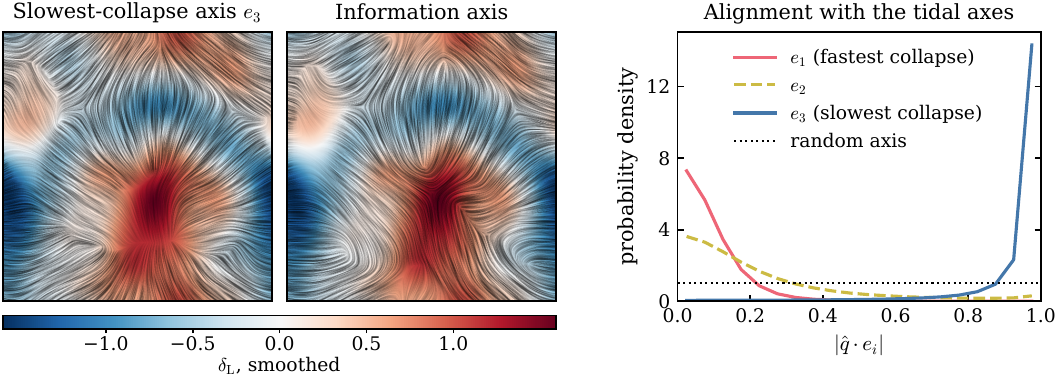}
  \caption{In the direction form ($\sigma=0.1$),
    the information axis follows the slowest-collapse
    axis of the initial tidal field.
    Left and center: on the slice of
    Figure~\ref{fig:modconv-map}, the slowest-collapse axis
    $e_3$ of the tidal tensor, computed from the
    true initial density, and the information
    axis $\hat q$, drawn over the smoothed linear
    density as a texture that follows the
    orientation of each axis in the plane of
    the slice and fades where the axis leaves
    the plane \citep{cabral1993}. 
    Right: distribution of the absolute cosine
    between the information axis and each
    eigenvector of the tidal tensor, over positions
    in $24$ held-out realizations; a randomly
    oriented axis gives a uniform distribution
    (dashed).}
  \label{fig:dir-gallery}
\end{figure*}

\subsection{Anisotropy of the information}
\label{sec:orientation}

The modulated and band forms assume that the information is isotropic in Fourier space: at each position it depends on the scale $|k|$ but not on the direction of $\mathbf{k}$. We now ask whether perturbations of the same scale
are equally well constrained along different directions.
To resolve this dependence, we introduce directional
filters with separate spatial maps. We retain a shared radial profile, which describes
the common scale dependence, and distribute its
information among seven directions:
\begin{equation}
  \begin{gathered}
    \Jn = \sum_{j=1}^{7} W_jD_jW_j, \\[2pt]
    W_j=F^{H}\mathrm{diag}
    \big(\kappa_j^{1/2}(\mathbf k)\big)F,
    \quad
    D_j=\mathrm{diag}\big(d_j(\mathbf r)\big), \\[2pt]
    \kappa_j(\mathbf k)=g(|k|)\,\omega_j(\hat k),
    \quad
    \omega_j(\hat k)=\frac{3}{7}
    (\hat k\cdot\hat n_j)^2.
  \end{gathered}
  \label{eq:dirs}
\end{equation}
Here $g$ is a learned radial profile shared by all
directions, and $0<d_j(\mathbf r)<1$.
The fixed directions $\hat n_j$ are the three
grid axes,
\[
  (1,0,0),\quad (0,1,0),\quad (0,0,1),
\]
and four body diagonals of the cube,
\[
  \begin{gathered}
    \frac{(1,1,1)}{\sqrt{3}},\quad
    \frac{(1,1,-1)}{\sqrt{3}},\\[2pt]
    \frac{(1,-1,1)}{\sqrt{3}},\quad
    \frac{(-1,1,1)}{\sqrt{3}}.
  \end{gathered}
\]
Each filter weights a wavevector according to
its alignment with $\hat n_j$.
The angular weights sum to one at every non-zero
wavevector, so equal spatial maps recover an
isotropic spectral operator.
The set of directions is preserved by the
symmetries of the cubic grid.

The maps describe both the spatial amplitude
and the relative directional weighting of the
information. We summarize their directional
structure through the orientation tensor
\begin{equation}
  T(\mathbf r)
  =
  \sum_j d_j(\mathbf r)\,
  \hat n_j\hat n_j^{\top}.
  \label{eq:orient-tensor}
\end{equation}
The principal eigenvector of $T$, $\hat q(\mathbf r)$,
which we call the information axis, identifies the
preferred wavevector orientation in this representation.
An information axis along $\hat n_1$, for example,
indicates that the observation best constrains
perturbations that oscillate along $\hat n_1$.

To interpret the anisotropy, we compare it
with the tidal tensor of the linear
gravitational potential.
In the Zel'dovich picture, its eigenvectors
set the principal axes of compression and
expansion \citep{zeldovich1970}.
We smooth the tensor on the same
$8\,h^{-1}\mathrm{Mpc}$ scale used for the
density and order its eigenvectors
$e_1$, $e_2$, and $e_3$ from fastest to
slowest collapse.

Figure~\ref{fig:dir-gallery} compares the
information axis with the slowest-collapse axis. 
The information axis closely follows $e_3$:
the mean absolute cosine between them is
${0.93}$, compared with $0.5$ for a random axis
(Figure~\ref{fig:dir-gallery}, right).
The information axis is also nearly
perpendicular to the fastest-collapse axis
$e_1$, with a mean absolute cosine of ${0.09}$.

These results connect the learned information
geometry to anisotropic gravitational collapse.
In the Zel'dovich picture, compression and
shell crossing begin along $e_1$, while
the flow along $e_3$ remains smooth for
longer. The signs
of the corresponding eigenvalues provide a dynamical
classification of cosmic-web environments \citep{hahn2007}.
The alignment of the information axis with
$e_3$ is consistent with this picture:
perturbations oscillating along the
slowest-collapse axis remain better
constrained by the late-time density field.
\section{Information in sparse tracers}
\label{sec:tracers}

The analysis so far assumes that the full matter density
field is observed. Under this assumption, proto-voids
retain more information about small-scale initial
features than regions that later collapse.
In practice, observational effects introduce additional
information loss. A survey samples the density field
through a finite number of tracers, leaving some regions
poorly observed even when their initial structure is
well preserved.
Here we isolate the effect of sparse sampling and
examine how it changes the information available
about the initial conditions.

\begin{figure*}[t]
  \centering
  \includegraphics[width=\linewidth]{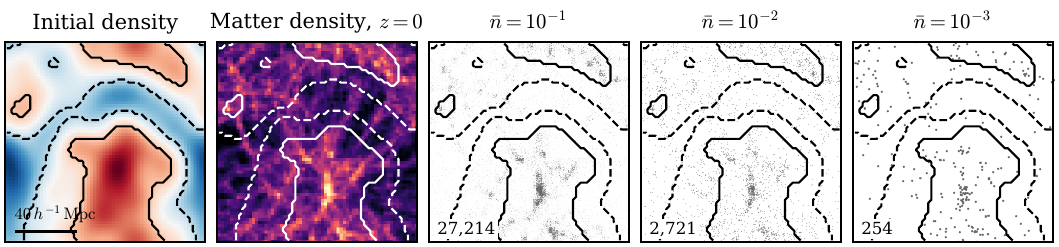}
  \caption{Sparse tracers sample proto-voids far more
    poorly than proto-halos. The panels show the
    observations compared in this section, on the slice of Figure~\ref{fig:modconv-map}.
    From left: the initial linear density
    $\delta_{\mathrm{L}}$ smoothed over
    $8\,h^{-1}\mathrm{Mpc}$, with proto-void
    (dashed) and proto-halo (solid) contours;
    the matter density at $z=0$, averaged over
    a slab of $16\,h^{-1}\mathrm{Mpc}$;
    and the Poisson tracers in the same slab
    at the three number densities.
    Tracer densities are labeled in
    $h^{3}\mathrm{Mpc}^{-3}$, with the number
    of tracers in the slab at lower left.}
  \label{fig:tracer-forward}
\end{figure*}

To isolate this effect, we replace the matter-density
observation with unbiased Poisson tracers.
The count in cell $i$ is drawn as
\begin{equation}
  N_i\sim\operatorname{Poisson}
  \left[
    \bar n V_{\mathrm{cell}}
    \big(1+\delta_i(z=0)\big)
  \right].
  \label{eq:tracer-observation}
\end{equation}
We consider three number densities,
$\bar n=10^{-1}$, $10^{-2}$, and
$10^{-3}\,h^{3}\mathrm{Mpc}^{-3}$,
corresponding to approximately $2\times10^{5}$,
$2\times10^{4}$, and $2\times10^{3}$ tracers
per box (Figure~\ref{fig:tracer-forward}).
For each density, we train a score network and
a band-form Fisher network using the same simulation
dataset and training procedure as before, with tracer
counts as the only observed channel.
A fresh Poisson realization is generated each time
a simulation is presented during training, so the
learned likelihood includes the sampling noise.
We evaluate all models on the held-out realizations
used in Section~\ref{sec:fisher}, at $\sigma=0.1$.
The tracers sample the same density field previously
observed in full, so differences between the
observation models arise from sampling alone.

Sparse sampling reduces the range of scales on
which the initial conditions are well constrained.
The volume-averaged information fraction falls
to one half at $k\simeq{0.55}\,\hMpc$ for the
matter field, compared with $0.28$, ${0.15}$,
and $0.07\,\hMpc$ for the three tracer densities,
respectively.
As the number density decreases, sampling noise
limits the information on progressively larger
scales. At $\bar n=10^{-3}\,h^{3}\mathrm{Mpc}^{-3}$,
the band $0.30<k<0.54\,\hMpc$ retains less than
$1\,\%$ of the information.

\begin{figure*}[t]
  \centering
  \includegraphics[width=\linewidth]{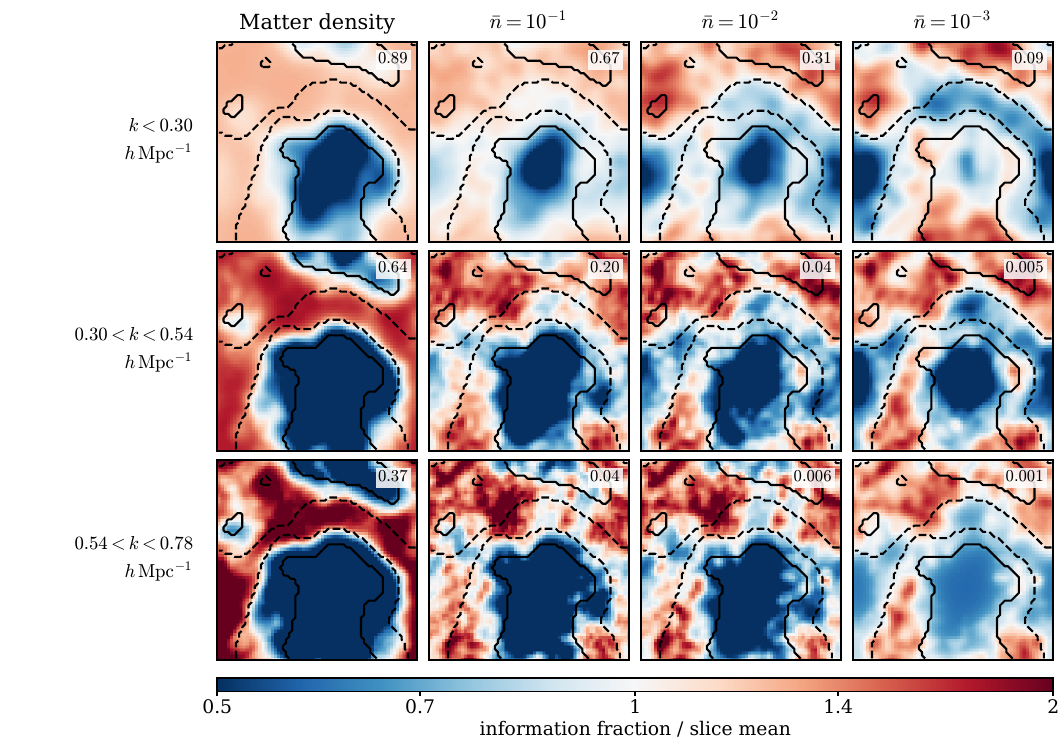}
  \caption{The environments that retain the most
    information change with tracer density and scale.
    The panels show band-form information maps at
    $\sigma=0.1$ on the slice of
    Figure~\ref{fig:tracer-forward}; columns compare
    the matter-density observation with the three
    tracer densities, and rows show the three
    lowest Fourier bands.
    For display, each map is smoothed with
    its band filter and divided by its mean
    over the slice, so the logarithmic color
    scale shows regions better constrained
    (red) or worse constrained (blue)
    than the slice average.
    The number in each panel gives the
    mean information fraction over the
    held-out realizations.
    At $\bar n=10^{-3}$, the second and third
    bands retain less than $1\,\%$ of the
    information, and their spatial patterns
    are dominated by noise.
    Contours are as in
    Figure~\ref{fig:tracer-forward}.}
  \label{fig:tracer-maps}
\end{figure*}

Sampling also changes where the information resides.
Figure~\ref{fig:tracer-maps} compares the
information-fraction maps for the matter field
and the three tracer densities.
For this comparison, each displayed map is
divided by its own mean, highlighting where
the information is concentrated relative to
the rest of the slice.
The absolute mean information fraction is
reported separately in each panel.

The environmental dependence reflects the joint
effects of gravitational evolution and sampling,
which remove information preferentially from
different regions.
Non-linear evolution makes the initial small-scale
structure harder to recover in proto-halos,
while sparse sampling leaves proto-voids poorly
constrained because they contain few tracers.
On large scales, sampling can reverse the
environmental ordering found for the matter field.
In the lowest band at
$\bar n=10^{-2}\,h^{3}\mathrm{Mpc}^{-3}$,
the information fraction is ${0.35}$
in proto-halos and ${0.22}$ in proto-voids.
Where both effects are important, the information
can instead peak at intermediate density.
At $\bar n=10^{-1}\,h^{3}\mathrm{Mpc}^{-3}$,
in the band $0.30<k<0.54\,\hMpc$,
the information fraction is highest in
initial-density decile ${5}$ and lower
in both the emptiest and densest regions. On smaller scales, the surviving information
can again favor underdense regions.
At $\bar n=10^{-1}\,h^{3}\mathrm{Mpc}^{-3}$,
in the band $0.54<k<0.78\,\hMpc$,
proto-voids retain ${2.3}$ times the information
of proto-halos, although the mean information
fraction is only ${0.04}$.

The preferred environment therefore depends on both
scale and tracer density: regions that preserve
their initial structure well may still be poorly
constrained if they contain few observed tracers.
The information accessible to a survey thus reflects
the joint effects of gravitational evolution and
sampling.

\section{Conclusions}
\label{sec:summary}

In this work, we developed a method to estimate
the Fisher information matrix from forward simulations
without evaluating the likelihood, building on
Fisher score matching \citep{sui2025}.
We applied it to a high-dimensional field-level
inference problem: reconstructing the initial conditions
from late-time observations.
The learned information geometry provides physical
insights into how the forward system preserves
or removes information.

For this application, we trained a network to
approximate the likelihood score of the late-time
matter density with respect to the white-noise
initial field, using particle-mesh simulations.
The learned score supports posterior sampling:
the posterior mean accurately recovers the
large-scale initial structure, and the samples
show good aggregate voxel calibration.
In Fourier space, coverage remains close to nominal across
all three scale ranges, with mildly overconfident credible
intervals on intermediate scales and mildly conservative
intervals on the largest scales.

Using this score and the proposed fitting method,
we trained Fisher information networks on the same
simulation dataset.
To interpret the high-dimensional field-level
Fisher matrix, we designed several structured
representations that probe different aspects
of its information geometry.
The modulated form combines a spatial amplitude
map with a shared spectrum.
It reveals both a decrease in information
towards small scales and a systematic reduction
in initially overdense regions, connecting
the learned information structure to the
environmental dependence of gravitational
evolution.

The band form assigns separate spatial maps
to different ranges of scale.
It shows that most of the large-scale information
survives throughout the volume, while the
transition to poorly constrained small-scale
structure occurs at larger wavelengths
in dense regions.
The loss of information therefore
depends jointly on scale and environment,
consistent with the earlier onset of
non-linear collapse in overdense regions.

The direction form resolves anisotropy through
directional filters and their spatial weights.
Its information axis closely follows the
slowest-collapse direction of the initial
tidal field, indicating that perturbations
oscillating along this direction remain
better constrained.
The alignment connects the fitted information
geometry to anisotropic gravitational collapse,
although the tidal tensor is used only
to interpret the result.

Applying the band form to sparse Poisson
tracers shows how observational sampling
further shapes the information.
Gravitational evolution and sparse sampling
remove information preferentially from
different environments: collapsed regions
lose initial structure, while underdense
regions contain few observed tracers.
Their joint effects change the recoverable
scales and can reverse the environmental
ordering found for the matter field,
with intermediate-density regions becoming
best constrained in some regimes.

These physical interpretations follow from
the aspects of the Fisher matrix resolved
by our chosen representations.
Other operator structures could expose
additional features of the information
geometry; combining scale and direction,
for example, would reveal how the preferred
orientation changes across scales.
The results demonstrate that quantitative
information analysis can recover recognizable
physical behavior from simulations and
provide a systematic way to investigate
how a forward system preserves or removes
information.

The forward models studied here are idealized
and do not represent a complete cosmological
survey.
Extending the analysis to pipelines
that include galaxy bias, redshift-space
distortions, survey selection, and observational
noise would reveal how these effects shape
the distribution of information in realistic
observations.
In initial-condition reconstruction, the dynamics are well
enough understood that we can check the inferred patterns
against physical expectations.
Applying the same approach to other field-level
or high-dimensional inference problems,
such as reconstructing fields from
$21\,\mathrm{cm}$ observations, could help
identify informative patterns and develop
physical insights into more complex
forward systems.

\begin{acknowledgments}
This work was supported by the Simons Foundation through the Simons
Collaboration on ``Learning the Universe,'' and in part by a grant of
access to OpenAI models through the ChatGPT for Academic Researchers
program. We used Claude Opus and GPT-Astra to help write and
optimize the code for network training, to reduce the computational cost
of some steps of the analysis, and to edit and review drafts of the
manuscript for clarity, consistency, and wording. All AI-generated output
was checked by the authors, who take full responsibility for the content
of this paper.
\end{acknowledgments}

\onecolumngrid

\appendix
\section{Fitting the Fisher matrix}
\label{app:fit}

This appendix establishes the validity of the Fisher-matrix fitting loss and describes the computational simplifications used to evaluate it in this paper.

\paragraph{The minimizer.}
Consider a Markov chain $\tth\rightarrow\bth\rightarrow x$,
with likelihood score $s(x,\tth)=\nabla_{\tth}\log p(x|\tth)$
and latent score $\tau=\nabla_{\tth}\log p(\bth|\tth)$.
The FSM identity gives
\begin{align}
  I(\tth)
  &= \E_{x|\tth}\!\left[s\,s^\top\right]
  \nonumber\\
  &= \E_{x|\tth}\!\left[
       \E[\tau|x,\tth]\,s^\top
     \right]
  \nonumber\\
  &= \E_{\bth,x|\tth}\!\left[\tau s^\top\right].
\end{align}
Thus the conditional mean of $\tau s^\top$ is the
Fisher matrix. A symmetric model $I_\phi(\tth)$ can
therefore be fitted by minimizing the squared-error loss.
Expanding this loss gives
\begin{align}
  \mathcal L(\phi)
  &= \E\!\left[
       \big\lVert I_\phi-\tau s^\top\big\rVert_F^2
     \right]
  \nonumber\\
  &= \E\!\left[
       \big\lVert I_\phi\big\rVert_F^2
       -2\,\tau^\top I_\phi s
     \right]+\mathrm{const.}
  \nonumber\\
  &= \E_{\tth}\!\left[
       \big\lVert I_\phi(\tth)-I(\tth)\big\rVert_F^2
     \right]+\mathrm{const.},
\end{align}
where the constants are independent of $\phi$.
Minimizing the fitting loss is therefore equivalent
to minimizing the expected squared Frobenius distance
to the Fisher matrix.

\paragraph{Evaluating the objective.}
The fitting objective requires the cross term
$\tau^{\top}I_{\phi}\hat s$ and the squared Frobenius norm
$\lVert I_{\phi}\rVert_F^2$. For the structured operators
used here, both can be evaluated through filtering and
multiplication of fields, without constructing the matrix.

The band and direction forms share the structure
\begin{equation}
  I_{\phi}=\sum_a W_aD_aW_a,
\end{equation}
where $D_a=\operatorname{diag}(d_a)$ multiplies a field
by a spatial map, and $W_a$ filters it with a real,
even Fourier kernel $w_a$. The cross term is therefore
\begin{equation}
  \tau^{\top}I_{\phi}\hat s
  =
  \sum_a\sum_{\mathbf r}
  d_a(\mathbf r)\,
  (W_a\tau)(\mathbf r)\,
  (W_a\hat s)(\mathbf r).
\end{equation}
To evaluate it, we filter each score field, multiply
the filtered fields by the corresponding map, and sum
over positions and components.

The squared norm can be evaluated similarly.
Let $q_{aa'}$ be the real-space convolution kernel
of $W_aW_{a'}$. Expanding the trace gives
\begin{align}
  \lVert I_{\phi}\rVert_F^2
  &=
  \sum_{a,a'}\operatorname{tr}
  \left(D_aW_aW_{a'}D_{a'}W_{a'}W_a\right)
  \nonumber\\
  &=
  \sum_{a,a'}\sum_{\mathbf r}
  d_a(\mathbf r)\,
  \big[q_{aa'}^2*d_{a'}\big](\mathbf r),
  \label{eq:frob-eval}
\end{align}
where $*$ denotes periodic convolution and $q_{aa'}^2$
is the pointwise square of the kernel. Each contribution
thus requires a convolution of one map with a kernel,
followed by an inner product with another map.
For disjoint bands, $W_bW_{b'}=0$ when $b\ne b'$,
so only the diagonal contributions remain.
For the seven overlapping direction filters, there
are $28$ distinct pairs, with off-diagonal contributions
counted twice.

The modulated form,
$I_{\phi}=M^{1/2}KM^{1/2}$, admits the same simplification:
\begin{equation}
  \tau^{\top}I_{\phi}\hat s
  =
  (M^{1/2}\tau)^{\top}K(M^{1/2}\hat s),
\end{equation}
and
\begin{equation}
  \lVert I_{\phi}\rVert_F^2
  =
  \operatorname{tr}(MKMK)
  =
  \sum_{\mathbf r}
  m(\mathbf r)\,
  \big[q_K^2*m\big](\mathbf r),
\end{equation}
where $q_K$ is the real-space convolution kernel of $K$.
All convolutions are evaluated with fast Fourier
transforms on the original grid, so the dense Fisher
matrix is never formed.

\section{Network and training details}
\label{app:training}

The score and Fisher networks use residual U-Net
blocks with periodic padding and three downsampling
stages, reaching an $8^{3}$ bottleneck with
self-attention.
The base channel width is $64$ for the score
network and $32$ for the Fisher networks.
The score network predicts $\sigma^{2}\hat s$,
which is divided by $\sigma^{2}$ to obtain
the likelihood-score estimate.
Each network is conditioned on $\sigma$ through
feature-wise linear modulation
(FiLM; \citealt{perez2018}).
A sinusoidal embedding of $\log\sigma$ supplies
channel-dependent scales and shifts for the
feature maps in each residual block.
Each network is therefore trained across
all corruption levels.

Training uses AdamW with weight decay $10^{-4}$,
batch size $8$ and gradient norms clipped
to one.
The learning rate follows a linear warm-up
and cosine decay.
For the score network, it peaks at $10^{-4}$
and decays to $10^{-6}$ over $500$ epochs;
for the Fisher networks, it peaks at
$2\times10^{-4}$ and decays to $6\times10^{-5}$
over $38$ epochs.
We maintain an exponential moving average
of the weights, with decay $0.9999$ for
the score network and $0.9995$ for the
Fisher networks.

The Fisher objective is evaluated in normalized
units, with the operator divided by $I_{\max}$
and the score factors normalized as
\begin{equation}
  \tau_n=\frac{\tau}{\sqrt{I_{\max}}},
  \qquad
  \hat s_n=\frac{\hat s}{\sqrt{I_{\max}}}.
\end{equation}
Network checkpoints are selected on the
validation set.
Training takes approximately $16$ GPU-hours
for the score network and $2$ GPU-hours
for each Fisher network on an NVIDIA GH200.

\section{A test with a known Fisher matrix}
\label{app:known-answer}

We test the procedure on a linear model whose Fisher matrix is known.
The model is the linear density field in redshift space
\cite{kaiser,Hamilton1998}, chosen so that the information is
anisotropic, with the line of sight as a known preferred direction.
We keep the $64^{3}$ grid of the inferred field and take one grid axis
as the line of sight.
The inference target is again the white-noise field $\bth$, and the
observation is its linear density field in redshift space with white
Gaussian noise,
\begin{equation}
  x(\mathbf k)
  =(1+\beta\mu^{2})\sqrt{P_{\mathrm{lin}}(k)}\,\bth(\mathbf k)
  +n(\mathbf k),
\end{equation}
where $\mu$ is the cosine of the angle between $\mathbf k$ and the
line of sight, $\beta=0.5$, and the noise power is
$P_N=5\,(h^{-1}\mathrm{Mpc})^{3}$.
The Fisher matrix is diagonal in Fourier space, with information
fraction
\begin{equation}
  f(k,\mu)=\frac{C}{C+N(k,\mu)},
  \qquad
  N(k,\mu)=\frac{P_N}{(1+\beta\mu^{2})^{2}P_{\mathrm{lin}}(k)},
\end{equation}
where $C=\sigma^{2}/(1+\sigma^{2})$ as in Section~\ref{sec:fsm}.
The information depends on scale and on direction, but not on position.

We train the score network and fit the modulated and direction
forms using the architectures and loss functions of the main
analysis. We fit both Fisher networks at $\sigma=0.1$.
We omit the band form because the information is uniform in
real space. Each optimal band map reduces to the mean of $f$
over its band, a scale dependence already resolved by the
modulated spectrum. Since the Fisher matrix is known, we can
compute the optimal solution within each family directly and
compare it with the trained network. The fitted maps of both
forms are uniform to within $1.5\%$.

\begin{figure}[!htb]
  \centering
  \includegraphics[width=\linewidth]{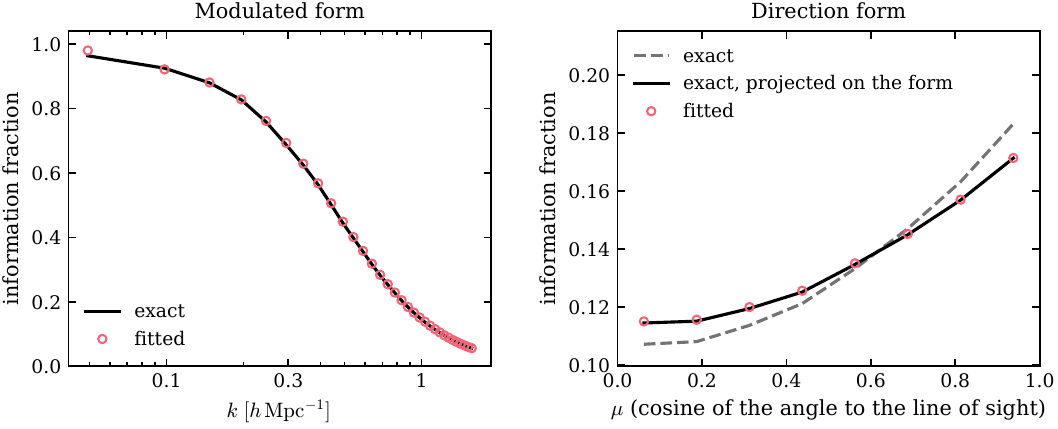}
  \caption{In a linear redshift-space model with a known Fisher
  matrix, the fitted operators recover the scale and directional
  dependence that each form can represent ($\sigma=0.1$).
    \emph{Left:} spectrum of the fitted modulated form
    against the exact information fraction averaged over
    shells of $k$.
    \emph{Right:} angular dependence of the fitted direction
    form against the exact matrix (dashed) and the exact
    matrix projected onto the direction form (solid).}
  \label{fig:known-answer}
\end{figure}

For the modulated form, the optimal spectrum is $f(k,\mu)$
averaged over $\mu$ at each $k$. The left panel of
Figure~\ref{fig:known-answer} shows that the fitted spectrum
agrees with this optimum to within $2\%$ for $k<2.5\,\hMpc$.
In the three highest bins, which lie in the corners of the
Fourier cube and contain $0.2\%$ of the modes, the fitted
spectrum is $2$--$6\%$ high, consistent with an error of the
same sign in the learned score.

For the direction form, the right panel of
Figure~\ref{fig:known-answer} shows how the information
fraction varies with $\mu$, averaged at fixed $\mu$ over
modes with $k\leq k_{\mathrm{Ny}}$. The direction form
assigns one angular dependence to all scales,
$f(k,\mu)\approx g(k)\,\omega(\mu)$, with $\omega$ linear in $\mu^2$.
The exact $f(k,\mu)$ does not factorize in this way. It is
nearly isotropic on large scales, while on small scales its
angular dependence approaches $(1+\beta\mu^2)^2$ up to an
overall amplitude. As with the forms in Section~\ref{sec:fisher},
the fitting objective therefore selects the closest approximation
within the chosen family. The dashed curve shows the exact
$f(k,\mu)$ averaged over $k$. The solid curve shows the same
average for the optimal member of the direction family,
obtained by minimizing the Frobenius distance to the exact
matrix. The two curves differ by up to $7\%$. The fitted
angular profile agrees with the optimal one to within $0.5\%$,
and its preferred axis is the line of sight in every cell.

\section{How the corruption level affects the information fraction}
\label{app:sigma}

The corruption level $\sigma$ sets both the width of the
smoothing kernel and the upper bound $I_{\max}$ against which
we measure Fisher information. Lowering $\sigma$ narrows the
kernel and raises this bound. As a toy example, consider a single mode of the linear Gaussian
model defined in Appendix~\ref{app:known-answer}. For a mode
with effective noise variance $N$, the information fraction is
$C/(C+N)$, where $C=\sigma^2/(1+\sigma^2)$. When $C\gg N$,
the fraction is close to one, so differences among well-measured
modes are compressed near the upper bound. Lowering $\sigma$
reduces $C$, making these differences more visible as $C$
becomes comparable to $N$. For weakly measured modes with
$N\gg C$, the fraction is already small and decreases further.

\begin{figure}[!htb]
  \centering
  \includegraphics[width=\linewidth]{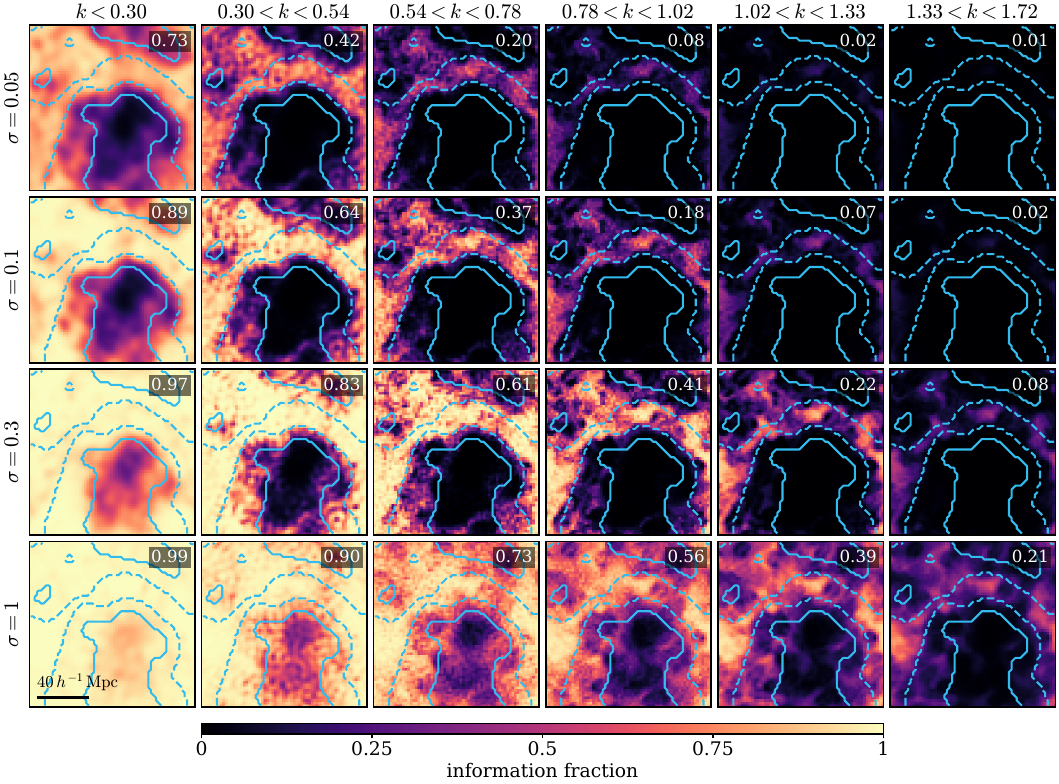}
  \caption{Lowering the corruption level reduces the information
  fraction in every band, but initially underdense regions
  retain more small-scale information than overdense regions
  at all four levels. Rows show decreasing $\sigma$ from bottom
  to top, and columns run from large to small spatial scales
  from left to right, with $k$ in $\hMpc$. As $\sigma$ decreases
  from $1$ to $0.05$, the mean fraction falls from $0.99$ to
  $0.73$ in the lowest band and from $0.56$ to $0.08$ at
  $0.78<k<1.02\,\hMpc$. All panels show the same slice, with
  dashed contours enclosing proto-voids and solid contours
  enclosing proto-halos. The number in each panel is the band
  mean over $200$ held-out realizations.}
  \label{fig:sigma-maps}
\end{figure}

To examine this effect in initial-condition reconstruction,
we extend the model's training range down to $\sigma=0.05$. Figure~\ref{fig:sigma-maps} shows the band-form
results at four levels within this range. In the lowest band
($k<0.30\,\hMpc$), the mean information fraction is close to
the upper bound at $\sigma=1$, reaching $0.99$. It falls to
$0.89$ at $\sigma=0.1$ and to $0.73$ at $\sigma=0.05$.
Small-scale information occupies a smaller part of the
normalized range. Over the same three corruption levels,
the mean fraction in the band $0.78<k<1.02\,\hMpc$ falls
from $0.56$ to $0.18$ and then to $0.08$.

The environmental ordering persists at all four corruption
levels shown. Initially underdense regions retain more
small-scale information than initially overdense regions,
and the contrast grows as $\sigma$ decreases. In the band
$0.78<k<1.02\,\hMpc$, the ratio of the mean information
fractions in the emptiest and densest $20\,\%$ of the volume
rises from $2$ at $\sigma=1$ to $7$, $20$, and $28$ at
$\sigma=0.3$, $0.1$, and $0.05$, respectively. 

Thus, while the environmental contrast grows as $\sigma$
decreases, the qualitative pattern across scales and
environments persists over the range tested. The information fractions and the size of the environmental contrast should be interpreted at the stated corruption level. We use $\sigma=0.1$ to show how the information
fraction varies across the initial field on both large and
small scales.

\clearpage

\twocolumngrid

\bibliography{references}

\end{document}